\pdfoutput=1
\documentclass[reprint,amsmath,amssymb,superscriptaddress,longbibliography]{revtex4-2}

\usepackage{graphicx}
\usepackage{bm}
\usepackage[colorlinks=true,allcolors=blue]{hyperref}

\begin{document}

\title{Electrostatic Gating and Contact Effects on Band Alignment and Trion Transfer across Mixed-Dimensional Interfaces}

\author{Ufuk Erk{\i}l{\i}\c{c}}
\email{ufuk.erkilic@riken.jp}
\affiliation{Nanoscale Quantum Photonics Laboratory, RIKEN Pioneering Research Institute, Saitama 351-0198, Japan}
\affiliation{Quantum Optoelectronics Research Team, RIKEN Center for Advanced Photonics, Saitama 351-0198, Japan}
\author{Nan Fang}
\affiliation{Nanoscale Quantum Photonics Laboratory, RIKEN Pioneering Research Institute, Saitama 351-0198, Japan}
\affiliation{Quantum Optoelectronics Research Team, RIKEN Center for Advanced Photonics, Saitama 351-0198, Japan}
\affiliation{School of Integrated Circuits, Huazhong University of Science and Technology, Wuhan 430074, China}
\author{Chee Fai Fong}
\affiliation{Nanoscale Quantum Photonics Laboratory, RIKEN Pioneering Research Institute, Saitama 351-0198, Japan}
\affiliation{Quantum Optoelectronics Research Team, RIKEN Center for Advanced Photonics, Saitama 351-0198, Japan}
\affiliation{Photonics-Electronics Integration Research Center, AIST, Tsukuba 305-8563, Japan}
\author{Yih-Ren Chang}
\affiliation{Nanoscale Quantum Photonics Laboratory, RIKEN Pioneering Research Institute, Saitama 351-0198, Japan}
\affiliation{Quantum Optoelectronics Research Team, RIKEN Center for Advanced Photonics, Saitama 351-0198, Japan}
\affiliation{Department of Electrical and Electronic Engineering, Kobe University, Hyogo 657-8501, Japan}
\author{Yuichiro K. Kato}
\email{yuichiro.kato@riken.jp}
\affiliation{Nanoscale Quantum Photonics Laboratory, RIKEN Pioneering Research Institute, Saitama 351-0198, Japan}
\affiliation{Quantum Optoelectronics Research Team, RIKEN Center for Advanced Photonics, Saitama 351-0198, Japan}

\begin{abstract}
Mixed-dimensional heterostructures combining one-dimensional (1D) and two-dimensional (2D) materials provide a platform for engineering interfacial excitonic processes and optoelectronic properties. In carbon nanotube (CNT)/WSe$_2$ heterostructures, efficient exciton and trion transfer from WSe$_2$ to CNTs has been demonstrated, yet the photoluminescence (PL) response of the WSe$_2$ donor, the roles of electrostatic gating, and interfacial doping remain unclear. Here, we investigate exciton and trion transfer in CNT/WSe$_2$ heterostructures using hyperspectral PL imaging and gate-dependent PL spectroscopy, providing simultaneous access to the optical responses of the donor WSe$_2$ and acceptor CNTs under controlled electrostatic conditions. Hyperspectral PL imaging shows pronounced quenching of the WSe$_2$ emission at the CNT interface. Spectral analysis reveals that trions are quenched more strongly than excitons, pointing to more efficient trion transfer. Through electrostatic gating measurements, we find that the charge-neutrality point of the CNT E$_{11}$ emission is shifted toward positive gate voltages. Given the p-type transport characteristics of WSe$_2$, we attribute this shift to hole doping of the CNTs through interfacial charge transfer. Comparison of heterostructures with and without electrodes reveals that contact-induced charge transfer substantially modifies the electrostatic landscape in CNT/WSe$_2$, switching the band alignment between type-I and type-II. The electrodes therefore act not only as electrical contacts but also as a means of tuning interfacial processes in low-dimensional heterostructures. These findings establish a comprehensive picture of exciton and trion transfer across the 1D--2D interface, highlighting interfacial doping and contact engineering as key strategies for controlling the optoelectronic properties of mixed-dimensional heterostructures.
\end{abstract}


\maketitle

\section{Introduction}

Van der Waals heterostructures assembled from low-dimensional materials have opened new frontiers in developing high-performance optoelectronic, photonic, and sensing devices through charge transport, strong light--matter interaction, and excitonic processes~\cite{Liu2016,Meng2023}. Notable examples include magic-angle twisted bilayer graphene exhibiting a superconducting phase~\cite{Cao2018}, and heterobilayers of transition metal dichalcogenides (TMDCs) hosting long-lived interlayer excitons that become trapped in periodic moir\'e potentials to form arrays of quantum emitters~\cite{Rivera2015,Seyler2019}. In addition to such 2D/2D stacks, 2D materials can be integrated with 0D or 1D nanomaterials to form mixed-dimensional heterostructures~\cite{Jariwala2017}. In particular, heterostructures combining one-dimensional carbon nanotubes (CNTs) with TMDCs provide a flexible platform for dimensionality and interface engineering. These hybrid systems host phenomena that are inaccessible in isolated 1D or 2D materials, including exciton reservoir effects and highly confined interfacial excitonic states~\cite{Fang2023,Fang2024,Blach2025,Lu2021}.

In 1D--2D heterostructures, strong Coulomb interactions and reduced dielectric screening stabilize bound excitons and trions, enabling their transfer across dimensional boundaries. Recent studies have demonstrated highly efficient exciton and trion transfer from TMDCs to CNTs, which are observed as enhanced CNT photoluminescence (PL) emission under resonant excitation of TMDC excitonic states~\cite{Fang2026}. These studies, however, have focused on the optical response of the acceptor CNTs, while how the exciton and trion population profiles of the donor TMDC evolve during transfer remain unexplored. The interfacial transfer processes can strongly modify PL intensity, spectral weight of exciton and trions, and recombination pathways. Monitoring the exciton and trion populations in TMDCs is therefore essential for establishing a microscopic picture of the transfer process in CNT/TMDC heterostructures.

Another unresolved aspect of the trion transfer process is the carrier polarity involved, determined by the doping conditions of the CNT and the TMDC. Carrier doping can be introduced intentionally through electrostatic gating or chemical functionalization~\cite{Yoshida2016,Tanaka2019,Ji2019}, but can also arise unintentionally from substrates and metal contacts in device structures~\cite{Itzhak2025,Jo2021,Pan2022}. At metal contacts in particular, work-function differences drive charge transfer which then dopes the adjacent semiconductor layer and reshapes the local electrostatic potential~\cite{Allain2015,Wang2022}. Because of the reduced dielectric screening in atomically thin materials~\cite{BenMhenni2025}, these perturbations can extend beyond the immediate contact region~\cite{Beck2020,Leonard2011,Mueller2009,Yi2015}. Even small variations in carrier density can shift Fermi levels, modify band alignment, and alter the relative populations of excitons and trions~\cite{Mak2013,Maruyama2020}. Understanding the interplay between interfacial charge transfer, excitonic processes, and electrostatic environment is critical for the design of electrically tunable low-dimensional optoelectronic devices.

Here, we investigate exciton and trion transfer in 1D--2D CNT/WSe$_2$ heterostructures using hyperspectral PL imaging and gate-dependent PL spectroscopy, providing simultaneous access to the optical responses of both the donor WSe$_2$ and acceptor CNTs. This allows us to elucidate interfacial transfer mechanisms, revealing the role of electrostatic conditions and doping in regulating the heterostructure properties. Photoluminescence excitation (PLE) spectroscopy on CNT/WSe$_2$ heterostructures reveals strong CNT E$_{11}$ emission accompanied by a prominent trion peak at lower energies under resonant excitation at the WSe$_2$ A-exciton energy (E$_\mathrm{A}$). 2D PL imaging of donor WSe$_2$ emission shows pronounced quenching at the heterostructure regions indicating efficient exciton and trion transfer into CNTs, with spectral analysis suggesting that trion transfer is stronger than exciton transfer. Gate-dependent PL measurements show CNT E$_{11}$ emission peaks at positive gate voltages consistent with hole doping by WSe$_2$, while transport measurements confirm WSe$_2$ layers in contact with Pt electrodes are strongly p-type, explaining the asymmetric gate response of E$_{11}$. Interestingly, trion emission from CNTs is largely insensitive to gating, implying positive trions form within WSe$_2$ before transfer to CNTs under resonant excitation. A comparison of heterostructures with and without electrodes uncovers a new role of metal contacts, which modify the band alignment even at heterointerfaces away from the electrodes and thereby enhance or suppress transfer depending on the CNT chirality. These results provide a comprehensive picture of exciton and trion transfer by investigating donor-side optical response and establish contact engineering as an additional strategy for controlling electronic properties in low-dimensional heterostructures, highlighting important design considerations for electrically tunable optoelectronic devices based on atomically thin semiconductors.

\section{Results and Discussion}

\begin{figure*}
\centering
\includegraphics[width=\textwidth]{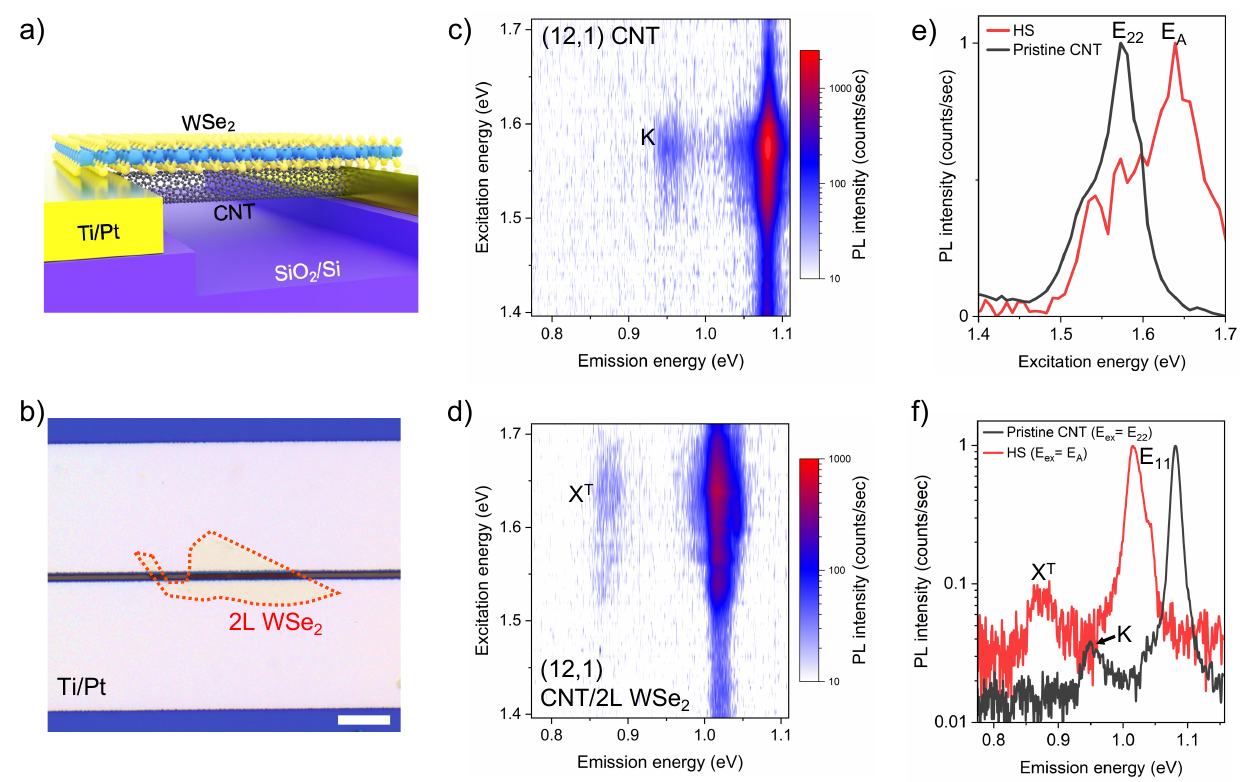}
\caption{\textbf{Heterostructure preparation and optical characterization.} (a) An illustration of a field-effect device with back-gate configuration where mixed-dimensional heterostructure of CNT and WSe$_2$ is in contact with source-drain electrodes over a trench on SiO$_2$/Si substrate. (b) Optical micrograph of a CNT/2L-WSe$_2$ heterostructure. Scale bar is 10~$\mu$m. (c) and (d) PLE maps of a (12,1) CNT before and after the transfer of a 2L WSe$_2$, respectively. (e) Normalized PLE spectra of (12,1) CNT E$_{11}$ emission before (black line) and after the WSe$_2$ transfer (red line) at the E$_{11}$ energies. (f) PL spectrum of the pristine CNT at E$_{22}$ excitation (black line) and in the heterostructure at E$_\mathrm{A}$ excitation (red line). The excitation power is 1~$\mu$W and the excitation polarization is aligned to CNT axis (125$^\circ$).}
\label{fig1}
\end{figure*}

Figure~\ref{fig1}a illustrates a schematic of an air-suspended WSe$_2$/CNT heterostructure (HS) with field-effect device geometry on a SiO$_2$/Si substrate. Device structures are fabricated as described in detail in the Methods section. Briefly, trenches are defined on a Si substrate by dry etching, followed by thermal oxidation to form a 100-nm-thick SiO$_2$ layer. Ti (2 nm)/Pt (20 nm) source and drain electrodes are then deposited by thermal evaporation, and air-suspended CNTs are subsequently grown across the predefined trenches by chemical vapor deposition~\cite{Moritsubo2010,Kumamoto2014,Yoshida2016}. Prior to WSe$_2$ flake transfer, the spatial positions of CNTs are determined by PL mapping along the trench, and their chiral indices are identified via PLE spectroscopy~\cite{Ishii2015}. The mixed-dimensional structures are assembled by transferring an exfoliated WSe$_2$ flake onto a selected air-suspended CNT using anthracene-assisted dry transfer~\cite{Otsuka2021}. Here, both CNT and WSe$_2$ are in contact with the Pt source-drain electrodes that are deposited next to the trenches. Optical microscopy (OM) image of resulting heterostructure, consisting of a bilayer (2L) WSe$_2$ and a few CNTs is given in Figure~\ref{fig1}b. Figure~\ref{fig1}c shows the PLE map of an individual pristine (12,1) CNT before WSe$_2$ transfer. A single peak appears at the E$_{22}$ excitation resonance (1.58 eV) and the E$_{11}$ emission energy (1.08 eV), which together identify the chirality of the nanotube. After a 2L WSe$_2$ flake is transferred onto the CNT, the PLE map changes drastically (Figure~\ref{fig1}d). First, the E$_{11}$ emission redshifts owing to dielectric screening by WSe$_2$, which indicates close contact between the two materials~\cite{Fang2023,Fang2024}. Second, a new excitation peak appears above the E$_{22}$ resonance at 1.64 eV, coinciding with the A-exciton energy (E$_\mathrm{A}$) of WSe$_2$. Third, a lower-energy emission peak (X$^{\mathrm{T}}$) emerges that is also resonant with E$_\mathrm{A}$, consistent with our recent report of trion transfer from WSe$_2$ to CNTs in mixed-dimensional heterostructures~\cite{Fang2026}.

Figure~\ref{fig1}e compares excitation spectra obtained from vertical cuts of the PLE maps at the E$_{11}$ emission energy. For the heterostructure, the new excitation peak coincides with E$_\mathrm{A}$ and is much more prominent than the E$_{22}$ resonance. Since E$_\mathrm{A}$ excitation selectively creates excitons in WSe$_2$, the resulting CNT E$_{11}$ emission shows that these excitons transfer into the CNT and recombine there. Figure~\ref{fig1}f compares PL spectra extracted at E$_{22}$ excitation for the pristine CNT and at E$_\mathrm{A}$ excitation for the heterostructure. The pristine CNT shows a typical (12,1) spectrum with the E$_{11}$ peak and a weak low-energy sideband from K-momentum dark excitons~\cite{Yoshida2016}. In the heterostructure, a pronounced X$^{\mathrm{T}}$ peak appears approximately 0.135 eV below E$_{11}$, in agreement with the trion binding energy reported for CNTs of comparable diameter~\cite{Matsunaga2011}. In the previous study, origin of the X$^{\mathrm{T}}$ peak has been confirmed by CNT diameter dependence of its emission energy~\cite{Fang2026}. These exciton and trion transfer processes have only been investigated through the acceptor CNT emission.

\begin{figure*}
\centering
\includegraphics[width=\textwidth]{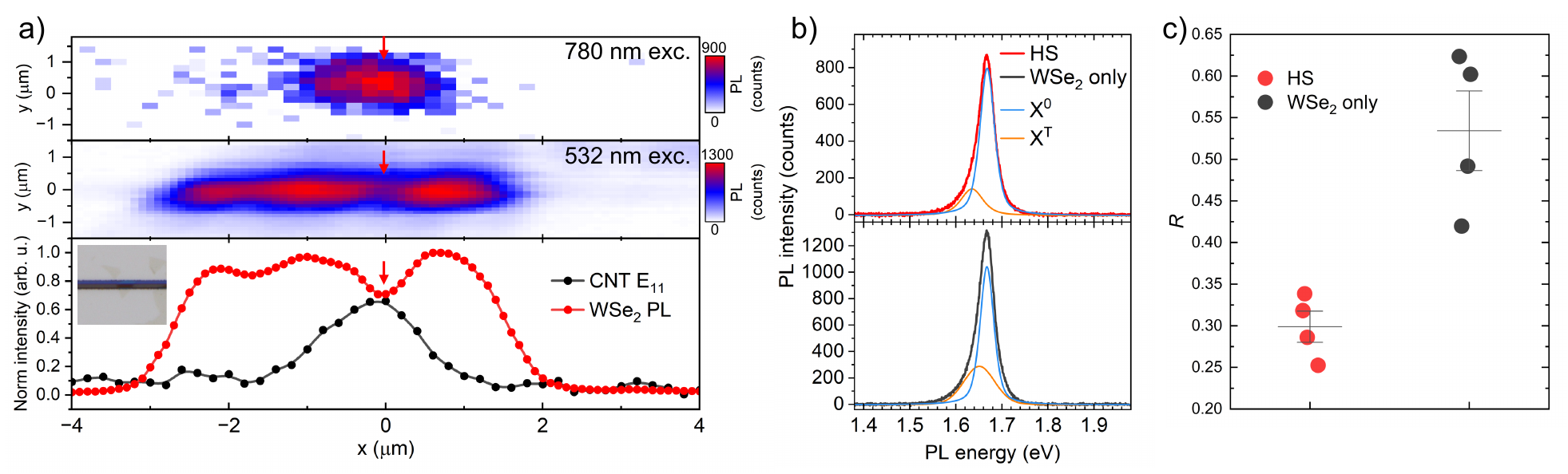}
\caption{\textbf{Exciton and trion transfer in a (9,7) CNT/1L-WSe$_2$ heterostructure.} (a) A 2D PL map of CNT PL emission at 0.95 eV (top panel) and monolayer WSe$_2$ PL emission at 1.64 eV (middle panel). The excitation power for CNT is 5~$\mu$W and for WSe$_2$ is 0.5~$\mu$W. Bottom panel shows a comparison of normalized PL intensities of WSe$_2$ A-exciton emission (red dots) and CNT E$_{11}$ emission (black dots) from the line-cuts along the trench. CNT position is marked with red arrows. Inset is an OM image of the corresponding heterostructure. (b) PL spectra of pristine WSe$_2$ away from CNTs (black line) and of WSe$_2$ at the quenching site (red line). (c) Integrated intensity ratio ($R$) of X$^{\mathrm{T}}$ and X$^{0}$ emission in pristine WSe$_2$ and in the heterostructure.}
\label{fig2}
\end{figure*}

To assess exciton and trion transfer from the WSe$_2$ donor perspective, we examine the optical response of a (9,7) CNT/1L-WSe$_2$ heterostructure in the spatial domain. Hyperspectral 2D PL imaging is performed for both the CNT E$_{11}$ and WSe$_2$ E$_\mathrm{A}$ emissions (Figure~\ref{fig2}a, top and middle panels, respectively). Here, the CNT PL signal serves to spatially define the nanotube position within the heterostructure. The overall PL intensity of the monolayer WSe$_2$ is higher in the suspended regions spanning the 1~$\mu$m trench due to the suppression of substrate-induced nonradiative recombination channels. Despite the enhanced PL intensity in the suspended regions, a pronounced PL quenching is observed at the CNT position where the CNT/WSe$_2$ heterointerface is located. Heterostructures prepared with multilayer WSe$_2$ also show similar PL quenching at the CNT sites (see Figure~S1 for a 2L-WSe$_2$/CNT heterostructure).

Since the integrated PL intensity does not distinguish between the exciton and trion contributions, we analyze PL spectra with double-peak fitting. Representative PL spectra of WSe$_2$ away from CNTs and at the heterointerface are given in Figure~\ref{fig2}b. Both PL spectra are well-fitted by two Voigt profiles, where we assign the high energy peaks to emission from neutral excitons (X$^{0}$) and the low energy peaks to emission from trions (X$^{\mathrm{T}}$)~\cite{Miyauchi2018,Sebait2021}. Both the exciton and trion PL intensities are quenched at the heterostructure, indicating that trion transfer to the CNT occurs alongside exciton transfer. Furthermore, the spectral weight of the trion peak is reduced at the heterointerface, suggesting that trion transfer is more efficient. To statistically verify this observation, we perform peak fitting of the PL spectra acquired at different spatial locations and extract the integrated intensity of the exciton ($A_\mathrm{X}$) and trion ($A_\mathrm{T}$) peaks. We define the integrated intensity ratio $R = A_\mathrm{T}/A_\mathrm{X}$ to quantify the relative strength of the exciton and trion transfer processes. Averaging over multiple spectra, we obtain $R = 0.53\pm0.05$ for pristine WSe$_2$ and $R = 0.30\pm0.02$ for the heterointerface. The smaller $R$ at the heterointerface shows that the trion component is more strongly suppressed relative to the exciton, indicating more efficient trion transfer across the interface.

\begin{figure}
\centering
\includegraphics[width=0.8\columnwidth]{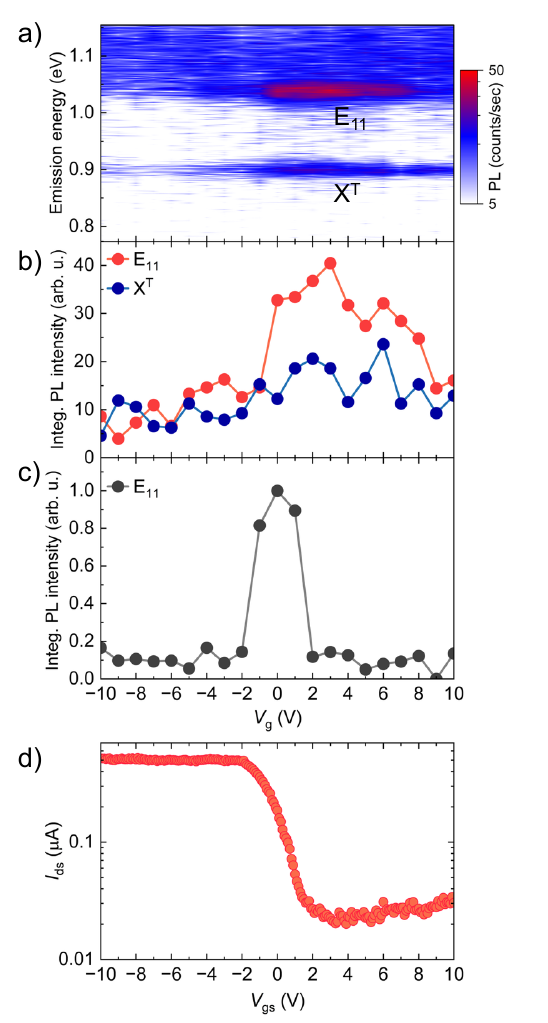}
\caption{\textbf{Gate-dependent PL spectroscopy.} The same (12,1) CNT/2L-WSe$_2$ heterostructure as in Figure~\ref{fig1} is used. (a) Gate-dependent PL map taken with E$_\mathrm{A}$ excitation with an excitation power of 2~$\mu$W. (b) Gate dependence of integrated E$_{11}$ (red dots) and X$^{\mathrm{T}}$ (blue dots) emissions at E$_\mathrm{A}$ excitation. (c) Gate dependence of normalized integrated E$_{11}$ emission of a pristine (12,1) CNT at E$_{22}$ excitation. The excitation power is 3~$\mu$W and the excitation polarization is aligned to CNT axis (90$^\circ$). (d) Transfer curve of 2L-WSe$_2$ at $V_\mathrm{DS} = 0.1$~V.}
\label{fig3}
\end{figure}

Now we turn our attention to gating effects on exciton and trion transfer processes. We perform PL measurements under the application of a vertical gate voltage on our field-effect devices. Figure~\ref{fig3}a shows the gate-dependent PL spectra of the (12,1) CNT/2L-WSe$_2$ heterostructure under E$_\mathrm{A}$ excitation and the integrated PL intensities of E$_{11}$ and X$^{\mathrm{T}}$ are shown in Figure~\ref{fig3}b. We observe that the E$_{11}$ PL intensity is maximized at $V_\mathrm{g} = 3.0$~V in the heterostructure. In comparison, E$_{11}$ emission of a pristine CNT is maximum at $V_\mathrm{g} = 0$~V and quenches rapidly at positive and negative voltages (Figure~\ref{fig3}c; also see Fig.~S2 for the gate-dependent PL spectra) consistent with previous reports~\cite{Yoshida2016,Yoshida2014,Jiang2015}. The shift of the E$_{11}$ PL maximum from 0 V in the pristine CNT to 3.0 V in the heterostructure indicates that the charge-neutrality point, corresponding to the gate voltage at which the net free carrier density is approximately zero, is shifted toward positive voltages in the heterostructure. The CNT in the heterostructure is initially hole-doped at zero bias and a positive gate voltage electrostatically compensates the holes, bringing the nanotube closer to charge neutrality and enhancing the excitonic PL emission. In contrast, X$^{\mathrm{T}}$ emission intensity remains mostly unaffected by the gate-field and can be even observed at the CNT charge-neutrality point (Figure~\ref{fig3}b, blue dots). In CNTs, trions are typically generated when a neutral exciton binds with an additional free charge already present in the nanotube~\cite{Yoshida2016,Tanaka2019,Santos2011,Matsunaga2011}. Persistence of trion emission even at the charge-neutrality point in the heterostructures suggests that the trions are directly transferred from the WSe$_2$ layer to the CNT.

To gain further insight into the hole doping at zero-bias in the CNT, we measure the transfer curve of the WSe$_2$ layer. The transfer characteristics of WSe$_2$ shown in Figure~\ref{fig3}d (red dots) display typical p-type behavior at $V_\mathrm{DS} = 0.1$~V~\cite{Zhang2025,Hu2026,Wu2025}. This is consistent with previous reports showing that high work-function metals, such as Pd and Pt, induce strong p-type characteristics in WSe$_2$ through charge transfer at the metal-semiconductor interface~\cite{Wang2022,Wang2021}. The transfer characteristics of WSe$_2$ correlate strongly with the gate dependence of the CNT E$_{11}$ emission (red dots in Fig.~\ref{fig3}b), which becomes almost completely quenched when WSe$_2$ is in its ON state. We therefore attribute the hole doping of the CNT at zero bias to charge transfer from WSe$_2$. Given the hole doping and the p-type character of WSe$_2$, the low-energy X$^{\mathrm{T}}$ peak in the CNT is consistent with positive trions. Unlike the E$_{11}$ emission, however, the X$^{\mathrm{T}}$ emission is largely insensitive to the gate voltage (Fig.~\ref{fig3}b). Together with the stronger quenching of the WSe$_2$ trion emission at the heterointerface (Fig.~\ref{fig2}c), this indicates that the positive trions are generated in WSe$_2$ and subsequently transferred to the CNT, rather than formed within the nanotube.

\begin{figure*}
\centering
\includegraphics[width=\textwidth]{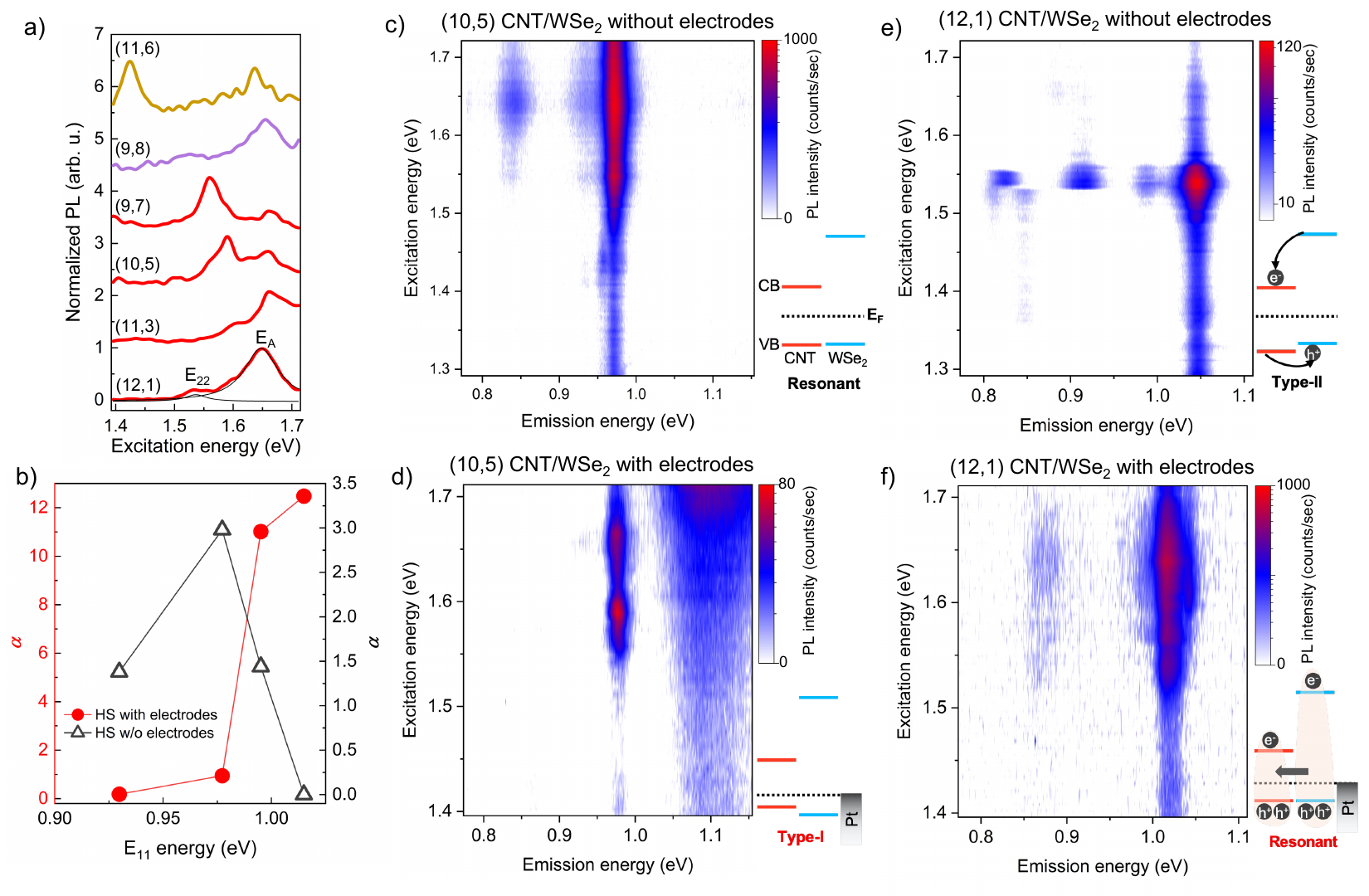}
\caption{\textbf{Effect of contact electrodes and band alignment modulation.} (a) PLE spectra of CNTs with various chiralities in heterostructures with 2L-WSe$_2$. (b) $\alpha$ factor ($\alpha = I(\mathrm{E_A})/I(\mathrm{E_{22}})$) as a function of E$_{11}$ energy for heterostructure without electrodes (black triangles) and with electrodes (red dots). (c) and (d) PLE maps of a (10,5) CNT/2L-WSe$_2$ heterostructure without and with contact electrodes, respectively. When the heterostructure is in contact with Pt electrodes, band alignment transitions from resonant to type-I. (e) and (f) PLE maps of a (12,1) CNT/2L-WSe$_2$ heterostructure without and with contact electrodes, respectively. Band alignment evolves into a resonant case from type-II when in contact with Pt electrodes. Figure insets correspond to the band alignments in those specific heterostructures. Black dashed lines depict the Fermi level (E$_\mathrm{F}$). The excitation power is 1~$\mu$W and the excitation polarization is aligned to CNT axes.}
\label{fig4}
\end{figure*}

The observed p-type behavior, together with previous reports of Pt-induced doping in WSe$_2$~\cite{Wang2022,Wang2021}, suggests that the metal contacts modify the band alignment of the heterostructure. Because low-dimensional systems are highly sensitive to electrostatic perturbations owing to reduced dielectric screening~\cite{Chernikov2014,Raja2017}, even small variations in carrier density can modify band alignment and exciton/trion ratio. We now compare PLE maps of the samples with and without Pt contacts to investigate how metal electrodes influence the heterostructure. Figure~\ref{fig4}a shows the normalized PLE spectra of CNTs with different chiralities in heterostructures in contact with Pt electrodes (individual PL spectra of the CNTs are given in Fig.~S3). To quantitatively evaluate the influence of contact electrodes on the exciton transfer efficiency, we define the efficiency factor~$\alpha = I(\mathrm{E_A})/I(\mathrm{E_{22}})$, where $I(\mathrm{E_A})$ and $I(\mathrm{E_{22}})$ are the peak intensities of the E$_\mathrm{A}$ and E$_{22}$ resonances, respectively, obtained from Gaussian fits. A higher $\alpha$ therefore indicates more efficient exciton transfer from WSe$_2$ to the CNT. Figure~\ref{fig4}b plots $\alpha$ as a function of E$_{11}$ for heterostructures with and without electrodes, showing that the electrodes cause a pronounced decrease or increase in $\alpha$ depending on the chirality.

The electrode induced changes in the extracted $\alpha$ values can be interpreted as modifications in band alignment, given that each comparison is made between heterostructures of identical chirality. Specifically, we examine two cases where the $\alpha$ factor is either decreased or increased by the electrodes and consider the corresponding band alignment in each case. For a (10,5)-CNT/2L-WSe$_2$ heterostructure without contact electrodes (Figure~\ref{fig4}c), both E$_{11}$ and X$^{\mathrm{T}}$ emissions are maximum when the heterostructure is excited at E$_\mathrm{A}$. This behavior is consistent with the resonant band alignment case as depicted in Figure~\ref{fig4}c. When the heterostructure is in contact with the Pt electrode (Figure~\ref{fig4}d), the PLE map completely changes. E$_{11}$ emission is no longer maximum at E$_\mathrm{A}$ excitation but rather shows comparable intensities at both E$_\mathrm{A}$ and E$_{22}$ excitations while the low energy X$^{\mathrm{T}}$ peak is diminished. Although exciton transfer remains observable as indicated by a modest $\alpha$ factor, it is less efficient than in the resonant case without electrodes. Such an observation is consistent with type-I band alignment where valence bands are detuned from resonance.

The opposite case, in which the electrode enhances exciton transfer, can also be understood by changes in band alignment. For a (12,1)-CNT/2L-WSe$_2$ heterostructure in the absence of electrodes, neither the A-exciton resonance nor trion emission is observed (Figure~\ref{fig4}e). Instead, the system exhibits characteristics consistent with a type-II heterostructure, showing multiple low-energy peaks that are in resonance with the E$_{22}$ excitation, attributed to interface exciton emission as reported previously~\cite{Fang2024}. When the heterostructure is contacted with the Pt electrode, interface exciton emission disappears and E$_{11}$ emission becomes maximum at the E$_\mathrm{A}$ excitation which indicates that exciton transfer is taking place (Figure~\ref{fig4}f). This difference can be explained by a transition from type-II to type-I band alignment, where resonant configuration is inferred from the high value of $\alpha$.

The substantial change in band alignment observed in the heterostructures with electrodes can be explained in terms of contact-induced charge transfer and subsequent Fermi-level equilibration. Unlike bulk semiconductors, in which contact-induced perturbations are screened within a depletion region below the interface, atomically thin semiconductors are perturbed throughout their thickness. Their low density of states and reduced dielectric screening also allow contact-induced doping to extend laterally beyond the contact region~\cite{Leonard2011,Mueller2009,Yi2015}. The Pt electrode withdraws electrons from WSe$_2$ owing to its high work function ($\sim$5.0 eV), lowering its Fermi level and inducing a strong p-type character~\cite{Wang2021,Wang2022}. Equilibration of the Fermi level across the CNT/WSe$_2$ interface then drives holes from WSe$_2$ to the CNT even away from the contacts, consistent with the hole doping observed in Figure~\ref{fig3}. Because the hole density remains relatively unaffected on the WSe$_2$ side due to its 2D nature, the resulting charge imbalance between the two materials forms an interfacial dipole that modifies the local electrostatic potential, raising the CNT bands relative to those of the WSe$_2$. Because the valence-band edges of the CNT and WSe$_2$ lie close in energy, the upward shift of the CNT valence band can tune the alignment. While electrostatic gating has been shown to switch interfacial transfer in TMDC heterobilayers from exciton dissociation to exciton funneling~\cite{Meng2020}, switching of the band alignment due to charge transfer from metal contacts has not been observed experimentally. Contact metals are usually chosen for efficient charge injection~\cite{Allain2015,Liu2018,Shen2021}, yet our results indicate that the choice of contact metal provides a new strategy for tailoring the electronic structure of van der Waals heterointerfaces.

\section{Conclusions}

In summary, we systematically investigate exciton and trion transfer in air-suspended CNT/WSe$_2$ mixed-dimensional heterostructures and demonstrate how static doping via gating and interfacial doping from contact electrodes critically govern carrier populations and interfacial transfer pathways across dimensional boundaries. PLE measurements reveal efficient exciton transfer from WSe$_2$ to the CNT, accompanied by the appearance of a low-energy CNT emission assigned to positive trions. Hyperspectral PL imaging captures strong quenching of the donor WSe$_2$ emission at the heterointerface. Detailed spectral analysis further indicates that trion quenching exceeds exciton quenching in WSe$_2$ PL emission, suggesting more efficient transfer of trions into the CNT. Gate-dependent measurements show that the charge-neutrality point of the CNT E$_{11}$ emission shifts toward positive voltages. Along with the pronounced p-type field-effect characteristics of WSe$_2$, the positive shift of the charge-neutrality point supports an interfacial charge-transfer mechanism that leads to hole-doped CNTs in the heterostructure. By comparing heterostructures fabricated with and without electrodes, we find that exciton and trion transfer can be enhanced or suppressed depending on the CNT chirality. Because electrode-induced perturbations can extend beyond the metal--semiconductor interface in atomically thin semiconductors, the band alignment can be switched by the introduction of high-work-function Pt contacts. Our results show that interfacial transfer in mixed-dimensional heterostructures is governed not only by the intrinsic band alignment but also by doping from the heterointerface and the metal contacts, factors that need to be taken into account in optoelectronic device design.

\section{Methods}

\subsection{Air-suspended CNT growth and heterostructure fabrication}

Air-suspended CNTs are grown on SiO$_2$/Si substrates with predefined trenches~\cite{Ishii2015}. First, trenches with width ranging from 0.5~$\mu$m to 4.0~$\mu$m are defined using electron-beam lithography (EBL), followed by CF$_4$ reactive ion etching to form 500-nm-deep trenches. In another round of EBL, windows near the trenches are patterned for the deposition of a 1.5--2.0 \AA{} thick Fe catalyst layer. For field-effect devices, Ti (2 nm)/Pt (20 nm) source and drain electrodes are thermally evaporated onto SiO$_2$/Si substrates with 100 nm thick oxide layer before forming catalyst windows~\cite{Yoshida2016}. CNTs are then synthesized by chemical vapor deposition at 800~$^\circ$C, using ethanol as the carbon source by bubbling the carrier gas through ethanol for 1 min~\cite{Moritsubo2010,Kumamoto2014}. To fabricate the heterostructures, commercially available WSe$_2$ crystals (HQ Graphene) are exfoliated onto a SiO$_2$/Si substrate, and the layer number is identified from the optical contrast of the flakes. After determining the CNT locations and WSe$_2$ thickness, anthracene-based dry transfer is used to pick up the selected WSe$_2$ flake and to place it onto the air-suspended CNTs~\cite{Otsuka2021}.

\subsection{Optoelectrical characterization}

PL measurements are conducted at room temperature using a custom-built confocal microscopy setup~\cite{Ishii2015,Li2021}. For CNT characterization, a tunable Ti:sapphire laser (700--900 nm) is used as the excitation source. A 100$\times$ objective lens with a numerical aperture (NA) of 0.65 is used to focus the laser beam onto the sample and to collect the emitted PL. The collected PL is dispersed using a 150 g/mm grating and detected with a liquid-nitrogen-cooled InGaAs diode array (PyLON-IR).

For WSe$_2$ PL measurements, a 532 nm laser is used as the excitation source. A 100$\times$ objective lens with an NA of 0.8 is employed. After collection, the PL is spectrally dispersed by a 300 g/mm grating and recorded with a CCD camera (PIXIS 256e).

For gate-dependent PL and transfer curve measurements, a DC voltage/current source monitor (ADCMT 6141A) is used. Data collection and multi-channel operation are performed using a data acquisition/data logger switch unit (Keysight 34970A).

\section*{Author Contributions}

The manuscript was written through contributions of all authors. All authors have given approval to the final version of the manuscript.

\begin{acknowledgments}
This work is supported by JSPS (\mbox{KAKENHI} \mbox{JP23H00262}, \mbox{JP25K21704}, \mbox{JP25K17919}, \mbox{JP25K23529}, \mbox{JP24K17627}), JST (\mbox{CREST} \mbox{JPMJCR25A1}, \mbox{ASPIRE} \mbox{JPMJAP2310}), and MEXT (\mbox{ARIM} \mbox{JPMXP1225UT1087}). We thank R-COMS\_RAP for technical support by the Advanced Manufacturing Support Team. The authors thank Dr. Akihiro Ishii for the preparation of substrates with field-effect geometry.
\end{acknowledgments}

\bibliography{refs}

\end{document}